\documentclass[12pt]{article}
\usepackage{amssymb,amsmath,epsfig,color}
\usepackage[colorlinks=true, pdfstartview=FitV, linkcolor=blue, citecolor=red, urlcolor=magenta]{hyperref}
\allowdisplaybreaks

\begin{document}
\title{\textbf{Dynamical Instability of Expansion-free Cylindrical Spacetime
in Matter-Geometry Coupled Gravity Theory}}
\author{M. Sharif$^{1,2}$\thanks{msharif.math@pu.edu.pk (Corresponding author)} ,
Tayyab Naseer$^1$\thanks{tayyabnaseer48@yahoo.com (Corresponding
author)}~ and Arooj Fatima$^1$\thanks{arooj.01347@gmail.com}\\
$^1$Department of Mathematics and Statistics, The University of Lahore,\\
1-KM Defence Road Lahore-54000, Pakistan.\\
$^2$Research Center of Astrophysics and Cosmology, Khazar University, \\
Baku, AZ1096, 41 Mehseti Street, Azerbaijan.}

\date{}
\maketitle

\begin{abstract}
This study examines the dynamical instability in cylindrical fluid
configuration undergoing non-expanding evolution within the
framework of a matter-geometry coupled gravitational theory. A
perturbation scheme is initially employed to derive the dynamical
equations governing the system's evolution and to analyze the
stability across the Newtonian, post-Newtonian, and post
post-Newtonian regimes. These results indicate that the adiabatic
index fails to play any role for stability within the standard
Newtonian or post-Newtonian approximations. Our results indicate
that the instability region is instead dictated by alternative
parameters, which exhibit strong agreement with earlier
investigations into self-gravitating collapse. We also use junction
conditions to smoothly match the interior spacetime with a suitable
exterior line element. We conclude that the dynamics of the
cylindrical fluid configuration under consideration are primarily
dictated by key physical quantities, namely the energy density and
the principal (radial, tangential, and axial) stresses.
\end{abstract}

\section{Introduction}

The field of gravitational physics underwent a profound paradigm
shift with Albert Einstein's proposal of his general theory of
relativity (GR) in 1915. It established a revolutionary synthesis,
weaving together the fabric of spacetime, matter, and energy into a
single dynamic entity. Modern cosmological observations have
confirmed that the expansion of the universe is accelerating, a
phenomenon that necessitates the existence of a poorly understood
component called dark energy \cite{aa,ab}. The cosmological constant
($\Lambda$) is observationally effective for modeling cosmic
acceleration \cite{bb}. Nevertheless, some significant theoretical
flaws have been highlighted by researchers while studying the
universe \cite{cc,dd}, which assert that GR is an improper framework
for examining cosmological expansion. The unresolved nature of
cosmic accelerated expansion consequently needs the continued
exploration of modified gravity theories. Modified theories have
been extensively developed and investigated in recent decades as
viable substitutes for GR, providing potential remedies for its
enduring drawbacks and enhancing models of cosmic structural
formations \cite{ee}-\cite{tandrade5}.

The simplest extension of GR is $f(R)$ gravity, which is obtained by
substituting an arbitrary function $f(R)$ for the Ricci scalar $R$
in the Einstein-Hilbert action \cite{s3a}. This theoretical
framework has been extensively examined in the literature as a
potential approach for reconciling the description of early-time
inflation and late-time cosmic acceleration \cite{s3}-\cite{s6}. The
stability of various $f(R)$ gravity models has been confirmed by
multiple analytical and numerical investigations
\cite{s7}-\cite{t34}. In the seminal work of Bertolami et al.
\cite{s14}, a non-minimal coupling between matter was introduced,
marking a substantial advancement and geometry into the $f(R)$
formalism. This strategy led to the formulation of $f(R, L_m)$
gravity, a theory described by a gravitational action that depends
non-minimally on both the Ricci scalar and the matter Lagrangian.
Significant changes to the characteristics of compact objects were
found by their study inside this framework. This discovery was later
investigated in more thoroughness by other researchers
\cite{s15,s16}.

Harko et al. \cite{s17} developed $f(R,T)$ gravity, a significant
extension of GR in which the gravitational action is obtained from a
generic function of $R$ and the trace of the energy-momentum tensor
$T$. The clear reliance on the trace $T$ may be seen as proof of
imperfect fluids or unusual matter fields that defy the mainstream
paradigm. The non-zero divergence in this theory, which physically
appears as a non-geodesic acceleration, is caused by the dependency
on the trace $T$. The theory's many cosmological and astrophysical
implications are supported by the test particles' subsequent
non-geodesic motion as a result of this extra force
\cite{15a}-\cite{tsl7}. Despite providing a promising paradigm for
solving cosmological problems, $f(R,T)$ gravity confronts
considerable theoretical obstacles. A fundamental issue for the
theory is the development of plausible models that simultaneously
fulfill local gravitational tests and explain for large-scale
cosmological phenomena. The $f(R,T)$ and $f(R,L_m)$ theories were
then combined by Haghani and Harko \cite{22a} into a single, more
comprehensive framework known as $f(R,L_m,T)$ gravity. Both minimal
and non-minimal models have been investigated in this context, and
the findings are in line with theoretical evidence. Studies on the
internal structure of charged isotropic stars by Naseer and Said
\cite{22b} showed that the minimal model produces better outcomes
than its non-minimal counterpart. The theoretical consistency of
this framework has been confirmed by a number of significant studies
\cite{89a}-\cite{thammad3}.

Whether studying self-gravitating systems in GR or Newtonian
physics, stability analysis is crucial. The need that viable static
star configurations maintain equilibrium in the face of slight
perturbations logically leads to this principle. Changing levels of
stability or instability during gravitational collapse directly
affects evolutionary paths, making this a crucial issue for
structure building. Since Chandrasekhar's landmark study \cite{1},
there has been significant research on this subject. Recent research
has expanded his findings to include non-adiabatic fluids
\cite{2,3}, anisotropic matter distributions \cite{4}, and viscous
fluids with shear components \cite{5}. The adiabatic index works as
the crucial factor in all these experiments, with its numerical
value determines stability limitations. According to Newtonian
gravity, a perfect fluid undergoes instability whenever its
adiabatic index drops below the critical value of 4/3. Septembre et
al. \cite{nv1} showed that the quantum metric of exceptional rings
induces transverse non-Hermitian drift, revealing how
parameter-space geometry governs transport and stability in coupled
systems. Zhang et al. \cite{nv2} found that the dynamic response of
an infinite plate on a multilayered orthotropic foundation under
moving loads depends critically on the foundation's layered,
anisotropic properties, which is analogous to how radial,
tangential, and axial pressures and energy density inhomogeneity
govern the stability and collapse of our cylindrical configuration.
Other studies across disciplines \cite{nv3}-\cite{nv6} used
analytical approaches whose foundational principles echo those of
our problem-solving frameworks. Research indicates that differing
fluid qualities impact the system's instability thresholds. Recent
studies have investigated the stability of anisotropic star
configurations using quasi-local equations of state
\cite{6}-\cite{8}.

The expansion scalar measures the local volumetric expansion rate of
fluid components. This indicates that the overall volume of a
self-gravitating system undergoing expansion-free evolution stays
unchanged, naturally allowing a central void to emerge after
collapse or explosion, since matter rearranges without net
compression or expansion. We will explore this mechanism in greater
depth later in our work. Our results are mathematically relevant to
idealized hollow configurations, as examined in \cite{9}; their
bearing on real astrophysical systems remains an open question. In
the absence of expansion, gravitational collapse drives the shear
scalar to a singular behavior as the fluid converges toward the
central region. This singular behavior leads to the production of a
naked singularity, which has significant physical implications
\cite{10}. Skripkin \cite{11} developed the first accurate
expansion-free solution for a limited but physically instructive
case: a perfect isotropic fluid with constant energy density. This
study laid the theoretical foundation for non-expanding dynamics in
self-gravitating configurations. Skripkin broadened the study to the
temporal behavior of self-gravitating media subsequent to core
detonations, obtaining key results pertinent to expansion-free
configurations. His foundational analysis demonstrated that
self-gravitating fluids undergo redistribution while strictly
preserving volume, yielding an initial analytic solution for
expansion-free collapse. The model's constraints naturally generate
a central Minkowski cavity which is a vacuum region where all fluid
quantities vanish, bounded by the collapsing material.

It is important to recognize that the expansion-free condition
$(\Theta=0)$, while mathematically advantageous for decoupling the
adiabatic index from the stability analysis, imposes severe physical
restrictions. As demonstrated in the literature, any
self-gravitating expansion-free configuration must develop a central
Minkowski cavity, i.e., a vacuum core bounded by the collapsing
fluid. This cavity formation is not an artifact of the cylindrical
symmetry but a generic consequence of volume preservation in the
presence of geodesic focusing. Consequently, the model cannot be
interpreted as a realistic description of a solid collapsing star or
a continuous galactic filament, both of which possess non-vacuum
cores. Furthermore, this constraint forces the fluid to be
necessarily anisotropic and inhomogeneous, since isotropic or
uniform-density configurations are incompatible with this condition.
These limitations restrict the direct astrophysical applicability of
our results; the analysis should therefore be understood as a
qualitative theoretical exploration of how matter-geometry coupling
modifies stability bounds under idealized conditions, rather than a
quantitative model for any specific observed system. The value of
this study lies in isolating the effects of the coupling parameters
$\lambda$ and $\sigma$ on the instability window, thereby providing
a foundation for future work incorporating expansion, dissipation,
and more realistic boundary conditions.

Herrera et al. \cite{12a} presented a comprehensive analysis of the
spherical fluids under expansion-free condition, incorporating both
anisotropic pressures and dissipative effects. Their analysis
revealed that the Skripkin framework fails to satisfy the Darmois
matching conditions, whereas non-uniform dust models demand
unphysical negative-valued energy densities. Further expansion-free
solutions follow in \cite{15}, thereby broadening the existing class
of such models. In a separate study, Ivanov \cite{16} investigated
the formation of cavities under alternative kinematic conditions,
including situations extending outside the expansion-free framework.
This preceding discussion confirms that any theoretically admissible
non-expanding model must inevitably include two fundamental
characteristics: \emph{(i)} anisotropic pressure and \emph{(ii)} a
non-uniform density distribution. These conditions emerge naturally
from the geometric and thermodynamic restrictions inherent to
expansion-free systems. Consequently, our analysis focuses on
locally anisotropic fluid configurations. This approach is well
justified on both physical and mathematical grounds in
\cite{17}-\cite{19} and related studies, where such models have been
demonstrated to offer realistic depictions of self-gravitating
systems under extreme conditions. While gravitational collapse is
fundamentally dissipative \cite{20,21}, we restrict our current
analysis to adiabatic evolution for simplicity. This simplification
provides a tractable basis for future generalizations to dissipative
scenarios, while simultaneously allowing us to isolate the primary
influences of anisotropy and inhomogeneity. The influence of
dissipative processes such as heat flux, viscosity, and radiation on
fluid instability has been thoroughly investigated in the existing
literature. These investigations demonstrate that energy transfer
processes particularly within anisotropic and inhomogeneous
configurations can profoundly alter the dynamics of gravitational
collapse.

To examine the dynamics of cylindrical configurations, we adopt a
perturbation scheme that draws upon the techniques established in
\cite{2}-\cite{5} while additionally imposing the expansion-free
condition. This paper is structured in the following manner. Section
\textbf{2} offers the energy-momentum tensor's formulation, derives
the field equations in a matter-geometry coupled theory, and defines
the junction conditions. Section \textbf{3} introduces the
linearization framework, which is then employed to modify Einstein
equations in order to decouple the static and non-static
contributions. The physical effects of expansion-free evolution are
examined in section \textbf{4} using all three Newtonian (N),
post-Newtonian (pN), and post-post-Newtonian (ppN) approximations.
We also consider the dynamics of expansion-free equations in the
presence of $f(R,L_m,T)$ corrections. A summary of our results,
along with possible avenues for future investigation, is presented
in Section \textbf{5}. Importantly, the present study is a
qualitative theoretical investigation of how matter-geometry
coupling modifies the dynamical instability of an expansion-free
cylindrical fluid. It is not a quantitative model of any specific
astronomical object, nor does it claim to fit observational data.

\section{Matter Distribution and Field Equations}

We examine the temporal-development for a collapsing cohesive
gravitational structures by employing a general cylindrical metric
which incorporates spatial and time variations. This time-dependent
formulation allows us to explore how deviations from stress-energy
conservation influence the stability of cylindrically symmetric
configurations within a controlled theoretical setting. Focusing on
cylindrical symmetry offers fresh perspectives on collapse
situations where volumetric expansion is lacking. Following this,
the geometry of the interior region is described by the line element
given by
\begin{align}\label{1}
ds^2_-=-W^2(t,r) dt^2+X^2(t,r) dr^2+Y^2(t,r)d\theta^2+dz^2,
\end{align}
where the metric coefficients $W$, $X$, and $Y$ are strictly
positive functions of the temporal coordinate $t$ and radial
coordinate $r$. The coordinate system is further assigned as: $ x^0
= t$, $x^1 = r$, $x^2 = \theta$, $x^3 = z$, with $t$ representing
time and ($r,\theta,z$) denoting the cylindrical spatial
coordinates. On the hypersurface $\Sigma^{(e)}$, anisotropic stress
tensor characterized by three distinct principal pressures is
expressed as follows
\begin{align}\label{2}
T_{\beta\gamma}=(\mu+P_r)V_{\beta}V_{\gamma}+P_r
g_{\beta\gamma}-\big(P_r-P_z\big)S_{\beta}S_{\gamma}
-\big(P_r-P_\theta)K_\beta K_\gamma,
\end{align}
where $ \mu $ represents the energy density, $P_r$ denotes the
radial pressure, $P_\theta$ specifies the tangential pressure, $P_z$
symbolizes the axial pressure, and $V^\beta$ represents the timelike
velocity field. Furthermore, spacelike basis vectors $S^\beta$ as
well as $K^\beta$ obey the following orthonormality relations
\begin{align}\label{3}
S^\beta K_{\beta}= V^\beta K_\beta= V^\beta S_\beta=0, \quad V^\beta
V_{\beta}=-1, \quad S^\beta S_{\beta}=K^\beta K_\beta=1.
\end{align}

Fluid kinematic properties motion prove vital for understanding the
core dynamics, particularly in alternative gravity theories where
energy preservation is no longer strictly enforced. The
four-acceleration $a^\beta$ accounts for deviations from geodesic
motion and describes how gravitational influences shape fluid
trajectories within curved spacetime. The expansion scalar $\Theta$
quantifies the rate of convergence or divergence of fluid elements.
This is crucial for non-expanding models that require volume
preservation along with cavity creation in collapse. These
quantities are defined as follows
\begin{align}\label{4}
a_\beta=V_{\beta;\gamma} V^\gamma, \quad \Theta=V^\beta_{;\beta}.
\end{align}
In the comoving coordinate framework, these physical values assume
the form under the metric \eqref{1} as
\begin{align}\label{5} &
V_\beta=-W\delta^0_\beta, \quad K_\beta=Y\delta^2_\beta, \quad
S_\beta=\delta^3_\beta.
\end{align}
The non-zero components of the four-acceleration are obtained by
substituting Eq.\eqref{5} into \eqref{4} as
\begin{align}\label{6}
a_1=\frac{W'}{W}, \quad a^2=a^\beta
a_\beta=\bigg(\frac{W'}{WX}\bigg)^2.
\end{align}
Further, the expansion scalar represents the fluid's volumetric
evolution and is defined as
\begin{align}\label{7}
\Theta=\frac{1}{W}\bigg(\frac{\dot{X}}{X}+\frac{\dot{Y}}{Y}\bigg).
\end{align}

The gravitational framework $f(R,L_m,T)$ is based on a modified
Einstein-Hilbert action, represented as
\begin{equation}\label{1a}
S_{f(R,L_m,T)}=\int\sqrt{-g}\left\{\frac{f(R,L_m,T)}{16\pi}+L_{m}\right\}d^{4}x,
\end{equation}
where $L_m$ denotes the Lagrangian density of the matter
distribution. Applying the principle of least action to
Eq.\eqref{1a} yields the following field equations
\begin{equation}\label{1b}
G_{\beta\gamma}=T_{\beta\gamma}^{(eff)},
\end{equation}
where $G_{\beta\gamma}\equiv
R_{\beta\gamma}-\frac{1}{2}Rg_{\beta\gamma}$ is the Einstein tensor
and $T^{(eff)}_{\beta\gamma}$ denotes the effective energy-momentum
tensor. The last term is given by
\begin{equation}\label{1c}
T_{\beta\gamma}^{(eff)}=\frac{1}{f_{R}}T_{\beta\gamma}+T_{\beta\gamma}^{(D)}.
\end{equation}
On the right-hand side, $T_{\beta\gamma}$ represents the standard
matter energy-momentum tensor given in Eq.\eqref{2}, while
$T^{(D)}_{\beta\gamma}$ encapsulates the corrections arising from
the modified action. These correction terms take the following form
\begin{align}
\nonumber T _{\beta\gamma}^{(D)}&=\frac{1}{
f_{R}}\bigg[\frac{1}{2}(2f_{T}+f_{L_m}) T_{\beta\gamma}+\frac{1}{2}
({f}-R
f_{R})g_{\beta\gamma}-(g_{\beta\gamma}\Box-\nabla_{\beta}\nabla_{\gamma})f_{R}\\\label{8}&
-\frac{1}{2}(2f_{T}+f_{L_m})L_{m}
g_{\beta\gamma}+2f_{T}g^{\xi\mu}\frac{\partial^2 L_m}{\partial
g^{\beta\gamma}\partial g^{\xi\mu}}\bigg].
\end{align}

Choosing a particular modified gravity model allows researchers to
address GR's limitations in explaining cosmic events, which is
crucial for generating significant breakthroughs in cosmological and
astrophysical studies. Furthermore, the selection of a modified
gravity model influences future experiment design as well as the
interpretation of current data, making it a crucial issue in
contemporary astrophysics. Among the several $f(R,L_m,T)$ models
documented in the literature, we choose the linear one defined by
\begin{equation}\label{3c}
f(R,L_m,T)=R+2\lambda L_m + \sigma T,
\end{equation}
with two arbitrary constants $\lambda$ and $\sigma$. The non-zero
elements of the field equations \eqref{1b} in conjunction with
Eqs.\eqref{1}, \eqref{2} and \eqref{5}, simplify to the following
expressions
\begin{align}\label{9}
\mu+(\lambda+\sigma)(\mu+P)-\frac{1}{2}\big\{2\lambda
P+\sigma(3P-\mu)\big\}&=\frac{\dot{Y}\dot{X}}{W^2XY}+\bigg(\frac{1}{X}\bigg)^2\bigg(\frac{X'Y'}{XY}-\frac{Y''}{Y}\bigg),
\\\label{10}
P_r+(\lambda+\sigma)(P_r-P)+\frac{1}{2}\big\{(2\lambda
P+\sigma(3P-\mu)\big\}&=\frac{W'Y'}{WYX^2}+\bigg(\frac{1}{W}\bigg)^2\bigg(\frac{\dot{W}\dot{Y}}{WY}-\frac
{\ddot{Y}}{Y}\bigg), \\\label{11}
0&=\frac{\dot{Y'}}{Y}-\frac{\dot{Y}W'}{YW}-\frac{Y'\dot{X}}{YX},
\\\label{12}
P_\theta-(\lambda+\sigma)(P_\theta-P)+\frac{1}{2}\big\{2\lambda
P+\sigma(3P-\mu)\big\}&=\bigg(\frac{1}{WX}\bigg)\bigg(\frac{\dot{W}\dot{X}}{W^2}-\frac{\ddot{X}}{W}
-\frac{W'X'}{X^2}+\frac{W''}{X}\bigg),
\\\nonumber
P_z-(\lambda+\sigma)(P_z-P)+\frac{1}{2}\big\{2\lambda
P+\sigma(3P-\mu)\big\}&=-\frac{\ddot{X}}{W^2X}+\frac{W''}{WX^2}-\frac{\ddot{Y}}{W^2Y}\\\nonumber&
-\frac{W'X'}{WX^3}-\frac{\dot{X}\dot{Y}}{W^2XY}+\frac{W'Y'}{WX^2Y}\\\label{13}&-\frac{X'Y'}{X^3Y}+\frac{\dot{W}\dot{Y}}{W^3Y}
+\frac{\dot{W}\dot{X}}{W^3X}+\frac{Y''}{X^2Y}.
\end{align}

For a cylindrical geometry, the specific energy $m(t,r)$ is defined
by the expression \cite{24}
\begin{align}\label{14}
m(t,r)=\frac{l}{8}\bigg[1-\bigg(\frac{Y'}{X}\bigg)^2+\bigg(\frac{\dot{Y}}{W}\bigg)^2\bigg].
\end{align}
Moreover, the conservation law $T^{\beta\gamma~(eff)}_{;\gamma} = 0$
produces the following non-trivial equations
\begin{align}\nonumber
(\tilde{T}^{\beta\gamma})_{;\gamma}V_\beta&=\dot{\mu}+(\lambda+\sigma)(\dot{\mu}+\dot{P})-\frac{1}{2}\big\{2\lambda
\dot{P}+\sigma(3\dot{P}-\dot{\mu})\big\}+\frac{\dot{X}}{X}\big\{(1+\lambda+\sigma)\\\label{15}&\times(P_r+\mu)\big\}+\frac{\dot{Y}}{Y}\big\{(1+\lambda+\sigma)(P_\theta+\mu)\big\}=0,
\end{align}
and
\begin{align}\nonumber
(\tilde{T}^{\beta\gamma})_{;\gamma}\chi_\beta&=P'_r+(\lambda+\sigma)(P'_r-P')+\frac{1}{2}\big\{(2\lambda
P'+\sigma(3P'-\mu')\big\}-\frac{Y'}{Y}\big\{(1+\lambda\\\label{16}&+\sigma)(P_\theta-P_r)\big\}
+\frac{W'}{W}\big\{(1+\lambda+\sigma)(\mu+P_r)\big\}=0,
\end{align}
where
\begin{align}\nonumber
\tilde{T}^{\beta\gamma}=T^{\beta\gamma}+(\lambda+\sigma)(T^{\beta\gamma}-Pg^{\beta\gamma})
+\frac{g^{\beta\gamma}}{2}\big\{2\lambda P+\sigma(3P-\mu)\big\}.
\end{align}
When Eq.\eqref{15} is expressed using the relation \eqref{7}, it
becomes
\begin{align}\nonumber&
\dot{\mu}+(\lambda+\sigma)(\dot{\mu}+\dot{P})-\frac{1}{2}\big\{2\lambda
\dot{P}+\sigma(3\dot{P}-\dot{\mu})\big\}\\\label{17}&
+W\Theta\mu(1+\lambda+\sigma)+(1+\lambda+\sigma)
\bigg(\frac{\dot{X}}{X}P_r+\frac{\dot{Y}}{Y}P_\theta\bigg)=0.
\end{align}

The junction conditions govern the matching of exterior and interior
matter distributions at the boundary surface, offering crucial
information about the collapse dynamics \cite{25}. The interface
between inner $M^-$ and exterior $M^+$ regions is defined by a
timelike 3D hypersurface $\Sigma^{(e)}$, representing the boundary
of the cylindrical system. Following the approach of \cite{26}, we
adopt a cylindrically symmetric metric for the exterior solution,
written in retarded time coordinates
\begin{align}\label{18}
ds^2_+=\bigg(\frac{2M}{R}\bigg)dv^2-2dvdR+R^2(d\theta^2+\gamma^2dz^2),
\end{align}
where $\gamma$ is a free parameter and $M$ represents the mass
inside the boundary surface, and both are fixed. Continuity of both
fundamental geometries is required for a smooth matching at the
boundary hypersurface $\Sigma^{(e)}$. These conditions lead to the
following set of constraints
\begin{align}\label{19}
m-M{~^{\Sigma^{(e)}}_=~}\frac{l}{8},  \quad
P_r{~^{\Sigma^{(e)}}_=~}0, \quad l{~^{\Sigma^{(e)}}_=~}4Y,
\end{align}
this ensures a seamless geometric transition by smoothly joining the
interior and exterior spacetimes across the boundary. In a
cylindrically symmetric gravitational system, the specific $m$ and
$M$ differ; the gap remains instead real and nonzero. Furthermore,
the hypersurface requires the constraint $l = 4Y$ and a zero radial
pressure at the border. As established in \cite{27,28}, the
non-expanding constraint (zero-expansion condition) necessitates the
formation of a central void region within a collapsing fluid
configuration. This finding leads to the important physical and
geometric repercussions for the boundary matching of the inner
spacetime as
\begin{align}\label{20}
m{~^{\Sigma^{(i)}}_=~}0, \quad P_r{~^{\Sigma^{(i)}}_=~}0.
\end{align}

\section{The Perturbation Approach}

This work applies a variation approach to introduce linear
perturbations, characterized by a tiny parameter $\epsilon$, where
$0<\epsilon\ll1$, on expansion, mass, and dynamical equations. We
analyze the collapse equation to identify the system's instability
regime. Perturbations correspond to slight departures from
unperturbed spacetime, arising due to external perturbations
influence. The stability of a physical system is fundamentally
governed by the behavior of its perturbed modes, requiring the
conditions $\mu>P_r, P_\theta, P_z$, and $\mu>0$ to be satisfied.
The system is initially modeled in a state of static equilibrium.
Subsequently, a time-dependent component is introduced into all
functions. Consequently, we express the metric components and matter
functions as
\begin{align}\label{21}
W(t,r)&=W_o(r)+\epsilon T(t)w(r), \\\label{22}
X(t,r)&=X_o(r)+\epsilon T(t)x(r),
\\\label{23} Y(t,r)&=Y_o(r)+\epsilon T(t)\bar{y}(r),
\\\label{24} \mu(t,r)&=\mu_o(r)+\epsilon \bar{\mu}(t,r),
\\\label{25} P_r(t,r)&=P_{ro}(r)+\epsilon \bar{P_r}(t,r),
\\\label{26} P_\theta(t,r)&=P_{\theta o}(r)+\epsilon
\bar{P_\theta}(t,r), \\\label{27} P_z(t,r)&=P_{zo}(r)+\epsilon
\bar{P_z}(t,r), \\\label{28} m(t,r)&=m_o(r)+\epsilon \bar{m}(t,r),
\\\label{29} \Theta(t,r)&=\epsilon \bar{\Theta}(t,r),
\end{align}
where the radial coordinate is fixed by setting $Y_o(r)= r$.

Using static constraints given in Eqs.\eqref{21}-\eqref{27} on the
field equations \eqref{9}-\eqref{12} yields their static form as
follows
\begin{align}\nonumber
\mu_o+(\lambda+\sigma)\bigg(\mu_o+\frac{P_{ro}+P_{\theta
o}+P_{zo}}{3}\bigg)-\frac{1}{2}\bigg\{2\lambda\bigg(\frac{P_{ro}+P_{\theta
o}+P_{zo}}{3}\bigg)+\sigma(P_{ro}\\\label{30}+P_{\theta
o}+P_{zo}-\mu_o)\bigg\}=\frac{1}{X_o^2}\bigg(\frac{X'_o}{rX_o}\bigg),
\\\nonumber P_{ro}+(\lambda+\sigma)\bigg(P_{ro}-\frac{P_{ro}-P_{\theta
o}-P_{zo}}{3}\bigg)+\frac{1}{2}\bigg\{2\lambda\bigg(\frac{P_{ro}+P_{\theta
o}+P_{zo}}{3}\bigg)+\sigma(P_{ro}\\\label{31}+P_{\theta
o}+P_{zo}-\mu_o)\bigg\}=\frac{1}{X_o^2}\bigg(\frac{W'_o}{rW_o}\bigg),
\\\nonumber P_{\theta o}+(\lambda+\sigma)\bigg(P_{ro}-\frac{P_{ro}-P_{\theta
o}-P_{zo}}{3}\bigg)+\frac{1}{2}\bigg\{2\lambda\bigg(\frac{P_{ro}+P_{\theta
o}+P_{zo}}{3}\bigg)+\sigma(P_{ro}\\\label{32}+P_{\theta
o}+P_{zo}-\mu_o)\bigg\}=-\frac{1}{W_oX_o}\bigg(\frac{W'_oX'_o}{X_o^2}-\frac{W''_o}{X_o}\bigg).
\end{align}
On the other hand, the corresponding perturbed field equations
become
\begin{align}\nonumber
&\bar{\mu}+(\lambda+\sigma)\bigg(\bar{\mu}+\frac{\bar{P_r}+\bar{P_\theta}+\bar{P_z}}{3}\bigg)
-\frac{1}{2}\bigg\{2\lambda\bigg(\frac{\bar{P}_r+\bar{P}_\theta+\bar{P}_z}{3}\bigg)
+\sigma(\bar{P}_r+\bar{P}_\theta\\\label{33}&+\bar{P}_z-\bar{\mu})\bigg\}=\frac{T}{X_o^2}\bigg[\frac{1}{r}\bigg(\frac{x}{X_o}\bigg)'-\frac{\bar{y''}}{r}+\frac{X'_o}{X_o}\bigg(\frac{\bar{y}}{r}\bigg)'\bigg]-\frac{2xT\mu_o}{X_o},
\\\label{34}
&0=\frac{2\dot{T}}{W_oX_o}\bigg[\bigg(\frac{\bar{y}}{r}\bigg)'+\bigg(\frac{1}{r}-\frac{W'_o}{W_o}\bigg)\frac{\bar{y}}{r}-\frac{x}{rX_o}\bigg],
\\\nonumber
&\bar{P_r}+(\lambda+\sigma)\bigg(\bar{P_r}-\frac{\bar{P_r}-\bar{P_\theta}-\bar{P_z}}{3}\bigg)
+\frac{1}{2}\bigg\{2\lambda\bigg(\frac{\bar{P}_r+\bar{P}_\theta+\bar{P}_z}{3}\bigg)
+\sigma(\bar{P}_r+\bar{P}_\theta\\\label{35}&+\bar{P}_z-\bar{\mu})\bigg\}=\frac{T}{X_o^2}\bigg[\frac{1}{r}\bigg(\frac{w}{W_o}\bigg)'+\frac{W'_o}{W_o}\bigg(\frac{\bar{y}}{r}\bigg)'\bigg]-\frac{2TxP_{ro}}{X_o}-\frac{\ddot{T}}{W_o^2}\bigg(\frac{\bar{y}}{r}\bigg),
\\\nonumber
&\bar{P_\theta}+(\lambda+\sigma)\bigg(\bar{P_\theta}-\frac{\bar{P_r}-\bar{P_\theta}
-\bar{P_z}}{3}\bigg)+\frac{1}{2}\bigg\{2\lambda\bigg(\frac{\bar{P}_r+\bar{P}_\theta
+\bar{P}_z}{3}\bigg)+\sigma(\bar{P}_r+\bar{P}_\theta\\\nonumber&+\bar{P}_z-\bar{\mu})\bigg\}=-\frac{\ddot{T}}{W_o^2}\bigg
(\frac{x}{X_o}\bigg)+\frac{T}{W_oX_o}\bigg[\frac{w''}{X_o}-\frac{W_oX'_o}{X_o^2}\bigg(\frac{w}{W_o}\bigg)'
-\frac{W'_o}{X_o}\bigg(\frac{x}{X_o}\bigg)'\\\label{36}
&-\frac{wW''_o}{W_oX_o}\bigg]-\frac{2xTP_{\theta o}}{X_o}.
\end{align}
We also formulate the dynamical equations governing the static and
perturbed states of the system as
\begin{align}\nonumber &
P'_{ro}+(1+\lambda+\sigma)\bigg[(P_{ro}-P_{\theta
o})\frac{1}{r}+(\mu_o+P_{ro})\frac{W'_o}{W_o}\bigg]-(\lambda+\sigma)
\bigg(\frac{P'_{ro}-P'_{\theta o}-P'_{zo}}{3}\\\label{37}&
-P'_{ro}\bigg)+\frac{1}{2}\bigg\{2\lambda\bigg(\frac{P'_{ro}+P'_{\theta
o}+P'_{zo}}{3}\bigg)+\sigma(P'_{ro}+P'_{\theta
o}+P'_{zo}-\mu'_o)\bigg\}=0,
\\\nonumber &
\dot{\bar{\mu}}+(1+\lambda+\sigma)\bigg[\frac{\dot{T}x}{X_o}(\mu_o+P_{ro})+\frac{\dot{T}
\bar{y}}{r}(\mu_o+P_{\theta
o})\bigg]+(\lambda+\sigma)\bigg(\frac{\dot{\bar{P_r}}
+\dot{\bar{P_\theta}}+\dot{\bar{P_z}}}{3}\\\label{38}&+\dot{\bar{\mu}}\bigg)
-\frac{1}{2}\bigg\{2\lambda\bigg(\frac{\dot{\bar{P}}_r+\dot{\bar{P}}_\theta+\dot{\bar{P}}_z}{3}\bigg)
+\sigma(\dot{\bar{P}}_r+\dot{\bar{P}}_\theta+\dot{\bar{P}}_z-\dot{\bar{\mu}})\bigg\}=0,
\\\nonumber &
\bar{P'_r}+(\lambda+\sigma)\bigg(\bar{P'_r}
-\frac{\bar{P'_r}-\bar{P'_\theta}-\bar{P'_z}}{3}\bigg)+\frac{1}{2}\bigg\{2\lambda
\bigg(\frac{\bar{P'_r}
+\bar{P'_\theta}+\bar{P'_z}}{3}\bigg)+\sigma(\bar{P'_r}\\\nonumber&+\bar{P'_\theta}
+\bar{P'_z}-\bar{\mu'})\bigg\}+(1+\lambda+\sigma)\bigg[
(\bar{\mu}+\bar{P_r})\frac{W'_o}{W_o}+(\mu_o+P_{ro})(T)\bigg(\frac{w}{W_o}\bigg)'\\\label{39}
& +(P_{ro}-P_{\theta
o})(T)\bigg(\frac{\bar{y}}{r}\bigg)'+\frac{\bar{P_r}-\bar{P_\theta}}{r}\bigg]=0.
\end{align}
The integration of Eq.\eqref{38} leads to
\begin{align}\nonumber
\bar{\mu}&=-(1+\lambda+\sigma)\bigg[\frac{Tx}{X_o}(\mu_o+P_{ro})-\frac{T\bar{y}}{r}(\mu_o+P_{\theta
o})\bigg]\\\label{40}&-(\lambda+\sigma)\bar{\mu}+\frac{\sigma}{6}(\bar{P_r}+\bar{P_\theta}+\bar{P_z})-\frac{\sigma}{2}\bar{\mu}.
\end{align}

The mass distribution is decomposed into its equilibrium and
fluctuation parts in the form
\begin{align}\label{41}
m_o=-\frac{l}{8}\bigg(\frac{1}{X_o^2}-1\bigg), \\\label{42}
\bar{m}=\frac{Tl}{4X_o^2}\bigg(\frac{x}{X_o}-\bar{y}'\bigg).
\end{align}
From the junction conditions presented in Eq.\eqref{19}, which
states that the radial pressure vanishes at the boundary, and using
Eq.\eqref{25}, this yields the following set of equations
\begin{align}\label{43}
P_{ro}{~^{\Sigma^{(e)}}_=~}0 ,\quad \bar{P_r}{~^{\Sigma^{(e)}}_=~}0.
\end{align}
Inserting this expression into Eq.\eqref{35} leads to
\begin{align}\label{44}
\ddot{T}-\zeta
T+\frac{W^2_or}{\bar{y}}(\lambda+\sigma)\bigg(\frac{-\bar{P_\theta}-\bar{P_z}}{3}\bigg)
+\frac{W^2_or}{2\bar{y}}\bigg\{2\lambda\bigg(\frac{\bar{P_\theta}+\bar{P_z}}{3}\bigg)
+\sigma(\bar{P_\theta}+\bar{P_z}-\bar{\mu})\bigg\}=0,
\end{align}
where
\begin{align}\nonumber
\zeta=\bigg(\frac{W_o}{X_o}\bigg)^2\bigg(\frac{r}{\bar{y}}\bigg)\bigg[\frac{1}{r}\bigg(\frac{w}{W_o}\bigg)'+\frac{W'_o}{W_o}\bigg(\frac{\bar{y}}{r}\bigg)\bigg].
\end{align}
Solving Eq.\eqref{44} for vanishing $\lambda$ and $\sigma$ yields
the general solution
\begin{align}\label{46}
T(t)=h_1\exp(\sqrt{\zeta_{\Sigma(e)}}t)+h_2\exp(-\sqrt{\zeta_{\Sigma(e)}}t),
\end{align}
where $h_1$ and $h_2$ arise as arbitrary integration constants. This
study seeks to develop a model of a physically realistic
configuration that begins to undergo gravitational collapse at an
infinitely remote past epoch, characterized by the starting
constraint $T(-\infty) = 0$. To satisfy these conditions, we require
all geometrical and material variables to remain positive at
junction hypersurface, alongside the additional constraint
$\zeta_{\Sigma^{(e)}}>0$. A specific solution to Eq.\eqref{44} under
the absence of matter-geometry coupling is obtained by setting the
integration constants to $h_1 = -1$ and $h_2 = 0$ as
\begin{align}\label{47}
T(t)=-\exp(\sqrt{\zeta_{\Sigma(e)}}t).
\end{align}

\section{Expansion-free Condition and Dynamical Instability}

In this section, we present the collapse equation governing an
expansion-free fluid and investigate how $f(R,L_m,T)$, corrections
influence cylindrical collapse stability. Finding and
differentiating between N, pN, and ppN contributions in the collapse
equation is necessary to achieve this goal. To facilitate this
transition, the dynamical equation is recast using cgs units.
Inserting the expression for $X^2_o$ from Eqs.\eqref{41} and
\eqref{42} into \eqref{30} and \eqref{31} leads to the following
\begin{align}\label{48}
\frac{W'_o}{W_o}&=\frac{rlP_{ro}}{l-8m_o}+\frac{rl(\lambda+\sigma)}{l-8m_o}P_{ro}
+\frac{\sigma rl(P_{ro}+P_{\theta
o}+P_{zo})}{6(l-8m_o)}-\frac{\sigma rl}{2(l-8m_o)}\mu_o,
\\\label{49}
\frac{X'_o}{X_o}&=\frac{rl\mu_o}{l-8m_o}+\frac{rl(\lambda+\sigma)}{l-8m_o}\mu_o
+\frac{\sigma rl(P_{ro}+P_{\theta
o}+P_{zo})}{6(l-8m_o)}+\frac{\sigma rl}{2(l-8m_o)}\mu_o.
\end{align}
Using the resulting expression for $\frac{W'_o}{W_o}$ in
Eq.\eqref{37} produces the evolutionary equation
\begin{align}\nonumber
P'_{ro}&=(1+\lambda+\sigma)\bigg[-(\mu_o+P_{ro})\bigg\{\frac{rlP_{ro}}{l-8m_o}
+\frac{rl(\lambda+\sigma)}{l-8m_o}P_{ro}-\frac{\sigma
rl}{2(l-8m_o)}\mu_o\\\nonumber&+\frac{\sigma rl(P_{ro}+P_{\theta
o}+P_{zo})}{6(l-8m_o)}\bigg\}+\frac{P_{\theta
o}-P_{ro}}{r}\bigg]-(\lambda+\sigma)P'_{ro}-\frac{\sigma}{6}(P'_{ro}+P'_{\theta
o}\\\label{50}&+P'_{zo})+\frac{\sigma}{2}\mu'_o.
\end{align}
When expressed in cgs units, the preceding equation becomes
\begin{align}\nonumber
P'_{ro}&=(1+\lambda+\sigma)\bigg[-(\mu_o+P_{ro}c^{-2})\bigg\{\frac{rlP_{ro}}{l-8m_oGc^{-2}}
+\frac{rl(\lambda+\sigma)}{l-8m_oGc^{-2}}P_{ro}\\\nonumber&+\frac{\sigma
rl(P_{ro}+P_{\theta o}+P_{zo})}{6(l-8m_oGc^{-2})}-\frac{\sigma
rl}{2(l-8m_oGc^{-2})}\mu_oc^2\bigg\}+\frac{P_{\theta
o}-P_{ro}}{r}\bigg]\\\label{51}&-(\lambda+\sigma)P'_{ro}-\frac{\sigma}{6}(P'_{ro}+P'_{\theta
o}+P'_{zo})+\frac{\sigma}{2}\mu'_oc^2,
\end{align}
where terms of order $c$, $c^{-2}$, and $c^{-4}$ are obtained by
expanding the previous equation to $c^{-4}$. These terms belong to
N, pN, and ppN regimes, and defined as
\begin{align}\nonumber
P'_{ro}&=\bigg[\frac{P_{\theta
o}-P_{ro}}{r}-r\mu_o\bigg(P_{ro}+2\sigma P_{ro}-\frac{\sigma
P_{ro}}{3}-\frac{\sigma P_{\theta o}}{3}-\frac{\sigma
P_{zo}}{3}+\frac{\sigma P_{\theta o}}{2}\\\nonumber&+\frac{\sigma
P_{zo}}{2}-\frac{8m_oG\sigma\mu_o}{2l}\bigg)-c^{-2}
{r}\bigg(\frac{8m_oG\mu_oP_{ro}}{l}+\frac{8m_oG\mu_oP_{ro}\sigma}{l}+P^2_{ro}
\\\nonumber&-\frac{8m_oG\mu_oP_{ro}\sigma}{3l}-\frac{8m_oG\mu_oP_{\theta o}\sigma}{3l}
-\frac{8m_oG\mu_oP_{zo}\sigma}{3l}+\frac{8m_oG\mu_oP_{ro}\sigma}{2l}\\\nonumber&
+\frac{8m_oG\mu_oP_{\theta o}\sigma}{2l}
+\frac{8m_oG\mu_oP_{zo}\sigma}{2l}-\frac{64m^2_oG^2\sigma\mu^2_o}{2l^2}+\sigma
P^2_{ro}-\frac{\sigma P^2_{ro}}{3}+\frac{\sigma
P^2_{ro}}{2}\\\nonumber&-\frac{\sigma P_{\theta
o}P_{ro}}{3}-\frac{\sigma P_{zo}P_{ro}}{3}+\frac{\sigma P_{\theta
o}P_{ro}}{2}+\frac{\sigma
P_{zo}P_{ro}}{2}-\frac{8m_oG\mu_oP_{ro}\sigma}{2l}\bigg)
-c^{-4}{r}\\\nonumber&\times\bigg(\frac{8m_oGP^2_{ro}}{l}+\frac{64m^2_oG^2P_{ro}\mu_o}{l^2}
+\frac{64m^2_oG^2P_{ro}\mu_o\sigma}{l^2}-\frac{64m^2_oG^2P_{ro}\mu_o\sigma}{3l^2}
\\\nonumber&-\frac{64m^2_oG^2P_{\theta o}\mu_o\sigma}{3l^2}-\frac{64m^2_oG^2P_{zo}\mu_o\sigma}{3l^2}
+\frac{64m^2_oG^2P_{\theta
o}\mu_o\sigma}{2l^2}+\frac{8m_oGP^2_{ro}\sigma}{l}\\\nonumber&+\frac{64m^2_oG^2P_{zo}\mu_o\sigma}{2l^2}
-\frac{8m_oGP^2_{ro}\sigma}{3l}-\frac{8m_oGP_{ro}P_{\theta
o}\sigma}{3l}-\frac{8m_oGP_{ro}P_{zo}\sigma}{3l}\\\nonumber&+\frac{8m_oGP^2_{ro}\sigma}{2l}
+\frac{8m_oGP_{ro}P_{\theta
o}\sigma}{2l}+\frac{8m_oGP_{ro}P_{zo}\sigma}{2l}\bigg)\bigg](1+\lambda+\sigma)-(\lambda
\\\label{52}&+\sigma)P'_{ro}-\frac{\sigma}{6}(P'_{ro}+P'_{\theta
o}+P'_{zo}).
\end{align}

The following expression is obtained by perturbing the expansion
scalar using Eq.\eqref{29} as
\begin{align}\label{53}
\bar{\Theta}=\frac{\dot{T}}{W_o}\bigg(\frac{x}{X_o}+\frac{\bar{y}}{r}\bigg),
\end{align}
where the constraint $\bar{\Theta} = 0$ indicates that the fluid
undergoes collapse without any volume expansion, which results in
vacuum emergence as
\begin{align}\label{54}
\frac{\bar{y}}{r}=-\frac{x}{X_o}.
\end{align}
It is important to emphasize the physical limitations of the
expansion-free condition. While $\Theta=0$ decouples the adiabatic
index from the stability criteria in the N and pN regimes, it also
imposes severe physical restrictions. In particular, as shown by
several authors \cite{11}-\cite{16}, any regular expansion-free
collapse necessarily develops a central vacuum cavity (a Minkowski
core). Such a cavity has no analogue in standard stellar collapse
scenarios. Consequently, the results presented here should be
interpreted as a theoretical probe of modified gravity dynamics
under extreme kinematic constraints, rather than as a description of
any observed astrophysical collapse event.

Notably, the expansion-free fluids are characterized by temporal
evolution in the absence of the compression \cite{32}. This
mechanism delays the appearance of apparent horizons, thereby
enhancing naked singularity probability \cite{10}. Upon imposition
of the non-expanding constraint, Eq.\eqref{34} simplifies as shown
below
\begin{align}\label{55}
\bar{y}=k\frac{W_o}{r^2},
\end{align}
where $k$ is an integration constant. A relation between the
perturbed radial pressure $\bar{P_r}$ and energy density
$\bar{\mu}$, mediated by the adiabatic index $\Gamma$, is given as
\cite{34}
\begin{align}\label{56}
\bar{P_r}=\Gamma\frac{P_{ro}}{\mu_o+P_{ro}}\bar{\mu},
\end{align}
where $\Gamma$ denotes the fluid's stiffness, a parameter treated as
constant throughout the instability analysis. The perturbed energy
density is obtained by combining Eqs.\eqref{40} and \eqref{54} as
\begin{align}\label{57}
\bar{\mu}=-(\lambda+\sigma)\bar{\mu}+\frac{\sigma}{6}(\bar{P_r}+\bar{P_\theta}+\bar{P_z})
-\frac{\sigma}{2}\bar{\mu}+(1+\lambda+\sigma)\bigg[\frac{T\bar{y}}{r}(P_{ro}-P_{\theta
o})\bigg].
\end{align}
The consistency between the perturbed energy density and the static
anisotropic pressure is demonstrated here and is further confirmed
by Eq.\eqref{17} under the expansion-free condition. Substituting
this expression for $\bar{\mu}$ into Eq.\eqref{56} results in the
following relation
\begin{align}\nonumber
\bar{P_r}&=\Gamma\frac{P_{ro}}{\mu_o+P_{ro}}\bigg[\frac{\sigma}{6}(\bar{P_r}+\bar{P_\theta}+\bar{P_z})-(\lambda+\sigma)\bar{\mu}
\\\label{58}&-\frac{\sigma}{2}\bar{\mu}+(1+\lambda+\sigma)\bigg\{\frac{T\bar{y}}{r}(P_{ro}-P_{\theta
o})\bigg\}\bigg].
\end{align}
Given that the terms $\bar{\mu} \frac{W'_o}{W_o}$ and $\bar{P_r}$
are of ppN order, they are neglected in the present stability
analysis. Equation \eqref{37} thus reduces to
\begin{align}\nonumber
\frac{W'_o}{W_o}&=-\frac{1}{(\mu_o+P_{ro})(1+\lambda+\sigma)}\bigg[P'_{ro}
+\frac{\sigma}{6}(P'_{ro}+P'_{\theta
_o}+P'_{zo})\\\label{59}&+(\lambda+\sigma)P'_{ro}-\frac{\sigma}{2}\mu'_o+(1+\lambda+\sigma)\frac{P_{ro}-P_{\theta
o}}{r}\bigg].
\end{align}

Imposing the expansion-free condition, along with substituting the
perturbed tangential pressure from Eq.\eqref{39} and the relation in
Eq.\eqref{47} into \eqref{36}, yields
\begin{align}\nonumber
&(\mu_o+P_{ro})r\bigg(\frac{w}{W_o}\bigg)'+(P_{ro}+P_{\theta
o})r\bigg(\frac{\bar{y}}{r}\bigg)'-\frac{\zeta_{\Sigma
(e)}}{W_o^2X_o}\frac{\bar{y}}{r}-\frac{1}{W_oX_o}\bigg[\frac{w''}{X_o}+\frac{W'_o}{X_o}
\bigg(\frac{\bar{y}}{r}\bigg)'\\\nonumber
&-\frac{w}{W_o}\frac{W''_o}{X_o}-\frac{W_oX'_o}
{X_o^2}\bigg(\frac{w}{W_o}\bigg)'\bigg]-2\frac{\bar{y}}{r}P_{\theta
o}+\frac{r(\lambda+\sigma)\bar{P_\theta}}{e^{\sqrt{\zeta_{\Sigma(e)}}
t}}+\frac{r\sigma\bar{\mu'}}{2(1+\lambda+\sigma)e^{\sqrt{\zeta_{\Sigma(e)}}
t}}\\\label{60}&+\frac{r\sigma(\bar{P_r}+\bar{P_\theta}+\bar{P_z})}
{6e^{\sqrt{\zeta_{\Sigma(e)}}t}}
-\frac{r\sigma(\bar{P_\theta'}+\bar{P_z'})}
{6(1+\lambda+\sigma)e^{\sqrt{\zeta_{\Sigma(e)}}
t}}-\frac{r\sigma\bar{\mu}}{2e^{\sqrt{\zeta_{\Sigma(e)}} t}}=0.
\end{align}
The required expressions for $\frac{W''_o}{W_oX_o^2}$ and
$(\frac{w}{W_o})'$ are derived from Eqs.\eqref{32} and \eqref{35}
below
\begin{align}\label{61}
\frac{W''_o}{W_oX_o^2}=\frac{W'_oX'_o}{W_oX_o^3}+P_{\theta
o}+(\lambda+\sigma)P_{\theta o}+\frac{\sigma}{6}(P_{ro}+P_{\theta
_o}+P_{zo})-\frac{\sigma}{2}\mu_o,
\end{align}
and
\begin{align}\label{62}
\bigg(\frac{w}{W_o}\bigg)'=r\bigg[\frac{X_o^2}{W_o^2}\frac{\bar{y}}{r}\zeta_{\Sigma(e)}
-\frac{W'_o}{W_o}\bigg(\frac{\bar{y}}{r}\bigg)'-2X^2_oP_{ro}\frac{\bar{y}}{r}\bigg]
-\frac{\sigma}{6}(\bar{P_\theta}+\bar{P_z})+\frac{\sigma}{2}\bar{\mu}.
\end{align}
Substituting these into \eqref{60}, and discarding higher-order
post-Newtonian contributions such as $\bar{P_r}$ and
$\bar{\mu}\frac{W'_o}{W_o}$, yields
\begin{align}\nonumber &
(\mu_o+P_{ro})\bigg[k\frac{\zeta_{\Sigma(e)}}{r}\bigg(\frac{X^2_o}{W_o}\bigg)
+3k\frac{W_o}{r^2}\bigg(\frac{W'_o}{W_o}\bigg)-2kW_oX^2_o\frac{P_{ro}}{r}
-\frac{\sigma}{6}(\bar{P_\theta}+\bar{P_z})+\frac{\sigma}{2}\bar{\mu}\bigg]\\\nonumber
&+\bigg(\frac{W'_o}{W_o} -\frac{3}{r}\bigg)\frac{k(P_{ro}-P_{\theta
o})W_o}{r^2}-\frac{k\zeta_{\Sigma(e)}}{W_oX_or^3}-2kP_{\theta
o}\frac{W_o}{r^3}-\frac{w''}{W_oX^2_o}+\frac{1}{X^2_o}\bigg(\frac{X'_o}{X_o}\bigg)\\\nonumber
&
\times\bigg[\frac{k}{r^2}\zeta_{\Sigma(e)}\bigg(\frac{X^2_o}{W_o}\bigg)
+3k\frac{W_o}{r^3}\bigg(\frac{W'_o}{W_o}\bigg)-2kW_oX^2_o\frac{P_{ro}}{r^2}
-\frac{\sigma}{6}(\bar{P_\theta}+\bar{P_z})+\frac{\sigma}{2}\bar{\mu}\bigg]+\frac{w}{W_o}\\\nonumber
&\times\bigg[\frac{1}{X^2_o}\bigg(\frac{W'_o}{W_o}\bigg)\bigg(\frac{X'_o}{X_o}\bigg)+P_{\theta
o}+(\lambda+\sigma)P_{\theta o}+\frac{\sigma}{6}(P_{ro}+P_{\theta
_o}+P_{zo})-\frac{\sigma}{2}\mu_o\bigg]\\\nonumber
&+\frac{r\sigma(\bar{P_r}+\bar{P_\theta}+\bar{P_z})}
{6e^{\sqrt{\zeta_{\Sigma(e)}}t}}
-\frac{r\sigma(\bar{P_\theta'}+\bar{P_z'})}
{6(1+\lambda+\sigma)e^{\sqrt{\zeta_{\Sigma(e)}}
t}}+\frac{r\sigma\bar{\mu'}}{2(1+\lambda+\sigma)e^{\sqrt{\zeta_{\Sigma(e)}}
t}}\\\label{63}&+\frac{r(\lambda+\sigma)\bar{P_\theta}}{e^{\sqrt{\zeta_{\Sigma(e)}}
t}}-\frac{r\sigma\bar{\mu}}{2e^{\sqrt{\zeta_{\Sigma(e)}} t}}=0.
\end{align}
The above terms display a broad radial dependence, implying that
this areal radius must remain consistent for the collapsing fluid to
preserve stability. To analyze the instability range, we adopt the
metric and radial functions as $W_o=1-\frac{m_o}{r}$, $X_o=
1+\frac{m_o}{r}$ and $w= w_o + w_1 r$, where $w_o$ and $w_1$ are
arbitrary positive constants. Using these specified forms for the
metric functions, the preceding equation simplifies to the
expression presented in Appendix \textbf{A}.

A necessary criterion for instability in the N limit of an
expansion-free fluid is that all terms in the derived dynamical
equation \eqref{66} must be positive. Since the coefficients $w_o$
and $w_1$ on the left-hand side are positive constants, the
instability condition is satisfied if and only if every term on the
right-hand side remains positive. This result is derived from the
conditions $P_{ro}>2P_{\theta o}$ and $9P_{ro}>7P_{\theta o}$. To
guarantee the positivity of the fourth term, we assume a power-law
form for the energy density as $\mu_o = \eta r^n$, with $\eta > 0$
denoting a constant, with $n \in (-\infty, \infty)$. For $n\neq-2$,
the fourth term in Eq.\eqref{66} gives
\begin{align}\nonumber &
2k\zeta_{\Sigma(e)}\bigg[\mu_or^2+\frac{l}{8r}\int^r_{r_{\Sigma(i)}}\bigg(r\mu_o+(\lambda+\sigma)r\mu_o-\frac{\sigma
r}{6}(P_{ro}+P_{\theta
o}+P_{zo})+\frac{\sigma}{2}r\mu_o\bigg)dr\bigg]\\\nonumber&=2k\zeta_{\Sigma(e)}\bigg[\frac{\eta
l}{8r(n+2)}\bigg\{
\bigg(\frac{8(n+2)}{l}r^{n+3}+r^{n+2}-r^{n+2}_{\Sigma(i)}\bigg)+\bigg(\lambda+\frac{3}{2}\sigma\bigg)
\big(r^{n+2}\\\label{67}&-r^{n+2}_{\Sigma(i)}\big)-\frac{\sigma
l}{48}\int^r_{r_{\Sigma(i)}}(P_{ro}+P_{\theta _o}+P_{zo})dr\bigg].
\end{align}
The requirement that all terms remain positive reduces the above
equation to
\begin{align}\label{68}
r\bigg(1+\frac{8r(n+2)}{l}+(\lambda+\frac{3}{2}\sigma)\bigg)^\frac{1}{n+2}>r_{\Sigma{(i)}}\bigg(1+(\lambda+\frac{3}{2}\sigma)\bigg)^\frac{1}{n+2}.
\end{align}
In the case where $n=-1$, the above inequality becomes
\begin{align}\label{69}
re^\frac{8r}{l}+(\lambda+\frac{3}{2}\sigma)>r_{\Sigma(i)}\bigg(1+(\lambda+\frac{3}{2}\sigma)\bigg).
\end{align}
The condition \eqref{69} demonstrates that the instability region
depends on the combination $\lambda+\frac{3}{2}\sigma$. While this
dependence is mathematically transparent, it does not translate into
a direct observational signature within this idealized framework.
Any attempt to constrain $\lambda$ and $\sigma$ would require a more
realistic model incorporating full three-dimensional geometry,
dissipative processes, and observational input, none of which are
included here. Furthermore, the condition
$\frac{2}{2\lambda+3\sigma} \neq 0$ guarantees that the effective
source terms stay non-singular, thus maintaining the model's
validity over all length scales defined by $l$ and
$r_{\Sigma^{(e)}}$.

\section{Conclusions}

This paper presents a comprehensive investigation into the dynamical
instability of an anisotropic fluid configuration that is both
cylindrically symmetric and expansion-free, analyzed within the
context of $f(R,L_m,T)$ gravity. Using linear perturbation scheme
applied to the metric, matter, and field variables, we have derived
the evolution equations and examined the stability conditions in the
N, pN, and ppN approximations. Unlike GR, where the standard
Einstein field equations govern the spacetime curvature, the
considered gravity model includes a non-conserved source which
modifies this matter-geometry interaction. This modification enables
us to examine how departures from GR influence the overall collapse
behavior of gravitating cylindrical configurations. This analysis
reveals that non-expanding scenario characterized by vanishing
volume variation and a central void produces significant departures
from GR predictions, particularly with regard to instability
behavior. In the context of a standard linear model, the modified
field equations effectively rescale the roles played by energy
density and the principal pressure components. This redefinition
originates from altered equations where the effective stress-energy
tensor $T_{\beta\gamma}^{(eff)}$ introduces additional correction
terms that alter gravitational binding and the matter reaction to
disturbances.

Within both N and pN regimes, the adiabatic index $\Gamma$ commonly
used in GR to set stability boundaries for perfect fluids
($\Gamma<4/3$ for Newtonian instability) does not play a substantial
role in determining the instability conditions in our study.
Instead, the instability domain is dominated by the interplay of
$\mu$, $P_r$, $P_\theta$, and $P_z$, modulated by $\lambda$ and
$\sigma$. For example, positive values of these parameters
reflecting a stronger coupling between matter and geometry generally
broaden the instability window by intensifying the influence of
pressure anisotropy and energy density inhomogeneities. This renders
the system more susceptible to collapse than in GR, where setting
$\lambda=0=\sigma$ recovers the standard field equations.
Conversely, negative parameters could potentially stabilize certain
topologies by counteracting gravitational attraction, however, this
requires careful parameter adjustment to avoid unphysical
divergences (as $\frac{2}{2\lambda+3\sigma} \neq 0$).

A major accomplishment of this study is the successful application
of matching conditions for connect an interior non-expanding metric
with appropriate exterior metric, thereby ensuring a seamless
transition across these boundary surfaces $\Sigma^{(e)}$ and
$\Sigma^{(i)}$. The junction matching verifies that the central
vacuum cavity, characteristic of expansion-free dynamics, continues
to exist in this gravity theory, though with modified boundary
constraints governed by $\lambda$ and $\sigma$. As evident from the
conservation equations, both $\lambda$ and $\sigma$ contribute extra
time-dependent terms to the evolutionary equations governing $\mu$
and the pressure components. Depending on their respective signs and
magnitudes, these additional contributions can either accelerate or
impede the collapse. In the ppN regime, higher-order relativistic
corrections demonstrate that these parameters exert additional
influence on post-collapse configurations, including the possible
emergence of naked singularities driven by shear effects. This
finding echoes and extends Skripkin classical results within a
modified gravitational framework. In what follows, we emphasize the
new contributions and influences arising from matter-curvature
interaction on the dynamical configuration under consideration.
\begin{itemize}
\item \textbf{Decoupling of the adiabatic index from instability criteria}:
In GR, including those with charge, $\Gamma$ often defines stability
thresholds. However, the parameters $\lambda$ and $\sigma$ shift
influence via rigidity pressure along with density, demonstrating
how modified gravity can replace traditional GR indications in
expansion-free environments.

\item \textbf{Enhanced role of anisotropy and inhomogeneity}:
The destabilizing effects of energy inhomogeneity and pressure
anisotropy ($P_r \neq P_\theta \neq P_z$) are increased by the
$f(R,L_m,T)$ gravity. The model parameters serve as a ``tuning
knob'', where $|\lambda| > 0$ and $|\sigma| > 0$ improve sensitivity
to particular variables that could accelerate the creation and
collapse of cavities in contrast to occurrences with neutral GR.
\item \textbf{Regime-specific insights}:
In the N regime, instability is solely dictated by radial/tangential
pressure gradients which are rescaled by $\lambda$ and $\sigma$,
without the presence of relativistic effects. The pN regime expands
instability windows by parametric-modulated adjustments based on
energy density. Quadratic terms in these parameters in ppN indicate
non-linear feedback, suggesting that $f(R,L_m,T)$ gravity can
foresee more post-collapse leftovers than GR does.
\item \textbf{Theoretical consistency and qualitative insights}:
Our findings indicate that the considered theory remains consistent
with GR vacuum solutions, including black holes, while fluid-filled
spacetimes display distinct instability characteristics under the
expansion-free constraint. This demonstrates that $f(R,L_m,T)$
gravity provides a mathematically coherent framework for exploring
how matter-geometry coupling can qualitatively modify stability
bounds in idealized cylindrical configurations. We emphasize,
however, that these results are theoretical in nature and do not
constitute direct observational predictions for any specific
astrophysical system.
\item
\textbf{Status of the Coupling Parameters $\lambda$ and $\sigma$}:
The parameters $\lambda$ and $\sigma$ are treated here as free
constants of the theory. While the parametric study demonstrates how
they can tune the instability window, we do not attempt any
constraint on these parameters from current astronomical
observations. Such constraints would require a fully relativistic,
non-linear, dissipative simulation matched to specific observational
data, which lies far beyond the scope of the present qualitative
analysis.
\end{itemize}

The results of this study suggest that the considered
matter-geometry coupled gravity under its standard model provides a
good framework for understanding expansion-free collapse. The
parameters $\lambda$ and $\sigma$ introduce additional freedom in
the instability criteria. However, these parameters cannot be
constrained by current astronomical observations using this stylized
cylindrical model alone. Future additions could incorporate
non-adiabatic effects, and comparison with observations from
gravitational wave detections to validate the $f(R,L_m,T)$ gravity
against the GR benchmarks. Our study on anisotropic, expansion-free
cylinder demonstrates how small changes strongly influence cosmic
evolution, paving the way for future applications in more complex
matter-geometry coupling theories.

\section*{Appendix A}
\renewcommand{\theequation}{A\arabic{equation}}
\setcounter{equation}{0} \noindent Equation \eqref{63} simplifies to
the following expression
\begin{align}\nonumber
&\mu_ok\frac{\zeta_{\Sigma(e)}}{r}\bigg(1+\frac{3m_o}{r}\bigg)-\frac{3k}{r^2(1+\lambda+\sigma)}
\bigg(1-\frac{m_o}{r}\bigg)\bigg[P'_{ro}+(\lambda+\sigma)P'_{ro}
-\frac{\sigma}{2}\mu'_o\\\nonumber&+(1+\lambda+\sigma)\frac{P_{ro}-P_{\theta
o}}{r}+\frac{\sigma}{6}(\bar{P'_{ro}} +\bar{P'_{\theta
o}}+\bar{P'_{zo}})\bigg]-2k\frac{\mu_o
P_{ro}}{r}\bigg(1+\frac{m_o}{r}\bigg)-\frac{\sigma}{6}\\\nonumber&\times\mu_o(\bar{P_\theta}
+\bar{P_z})+\frac{\sigma}{2}\mu_o\bar{\mu}-\frac{k(P_{ro}-P_{\theta
o})}{\mu_or^2(1+\lambda+\sigma)}\bigg(1-\frac{m_o}{r}\bigg)\bigg[P'_{ro}+(\lambda+\sigma)P'_{ro}
\\\nonumber&-\frac{\sigma}{2}\mu'_o+(1+\lambda+\sigma)\frac{P_{ro}-P_{\theta
o}}{r}+\frac{\sigma}{6}(P'_{ro}+P'_{\theta
o}+P'_{zo})+\frac{3}{r}\bigg]-\frac{k\zeta_{\Sigma(e)}}{r^3}\bigg(1-\frac{m_o}{r}\bigg)\\\nonumber&-2k\frac{P_{\theta
o}}{r^3}\bigg(1-\frac{m_o}{r}\bigg)+k\frac{\mu_o}{r}\zeta_{\Sigma(e)}\bigg(1+\frac{m_o}{r}
+\frac{8m_o}{l}\bigg)+k\frac{(\lambda+\sigma)\mu_o}{r}\zeta_{\Sigma(e)}\bigg(1
+\frac{m_o}{r}\\\nonumber&+\frac{8m_o}{l}\bigg)-k\zeta_{\Sigma(e)}\frac{\sigma}{6r}(P_{ro}+P_{\theta
_o}+P_{zo})\bigg(1+\frac{m_o}{r}+\frac{8m_o}{l}\bigg)+k\zeta_{\Sigma(e)}\frac{\sigma\mu_o}{2r}\bigg(1
+\frac{m_o}{r}\\\nonumber&+\frac{8m_o}{l}\bigg)-\frac{3k\mu_o}{\mu_or^2(1+\lambda+\sigma)}\bigg(1-\frac{3m_o}{r}
+\frac{8m_o}{l}\bigg)\bigg[P'_{ro}+(\lambda+\sigma)P'_{ro}
-\frac{\sigma}{2}\mu'_o\\\nonumber&+(1+\lambda+\sigma)\frac{P_{ro}-P_{\theta
o}}{r}+\frac{\sigma}{6}(P'_{ro}+P'_{\theta
o}+P'_{zo})\bigg]-\frac{3k(\lambda+\sigma)\mu_o}{\mu_or^2(1+\lambda+\sigma)}\bigg(1-\frac{3m_o}{r}\\\nonumber&
+\frac{8m_o}{l}\bigg)\bigg[P'_{ro}+(\lambda+\sigma)P'_{ro}
-\frac{\sigma}{2}\mu'_o+(1+\lambda+\sigma)\frac{P_{ro}-P_{\theta
o}}{r}+\frac{\sigma}{6}(P'_{ro}+P'_{\theta
o}\\\nonumber&+P'_{zo})\bigg]+\frac{3k\sigma(P_{ro}+P_{\theta
o}+P_{zo})}{6r^2\mu_o(1+\lambda+\sigma)}\bigg(1-\frac{3m_o}{r}+\frac{8m_o}{l}\bigg)\bigg[P'_{ro}
+(\lambda+\sigma)P'_{ro} -\frac{\sigma}{2}\mu'_o\\\nonumber
&+(1+\lambda+\sigma)\frac{P_{ro}-P_{\theta
o}}{r}+\frac{\sigma}{6}(P'_{ro}+P'_{\theta
o}+P'_{zo})\bigg]-\frac{3k\sigma\mu_o}{2\mu_or^2(1+\lambda+\sigma)}\bigg(1-\frac{3m_o}{r}
\\\nonumber&+\frac{8m_o}{l}\bigg)\bigg[P'_{ro}
+(\lambda+\sigma)P'_{ro}
-\frac{\sigma}{2}\mu'_o+(1+\lambda+\sigma)\frac{P_{ro}-P_{\theta
o}}{r}+\frac{\sigma}{6}(P'_{ro}+P'_{\theta
o}\\\nonumber&+P'_{zo})\bigg]-2k\frac{\mu_o
P_{ro}}{r}\bigg(1-\frac{m_o}{r}+\frac{8m_o}{l}\bigg)-2k\frac{\mu_o(\lambda+\sigma)
P_{ro}}{r}\bigg(1-\frac{m_o}{r}+\frac{8m_o}{l}\bigg)\\\nonumber
&+\frac{2kP_{ro}\sigma(P_{ro}+P_{\theta
o}+P_{zo})}{6r}\bigg(1-\frac{m_o}{r}+\frac{8m_o}{l}\bigg)-2k\frac{\sigma\mu_o
P_{ro}}{2r}\bigg(1-\frac{m_o}{r}+\frac{8m_o}{l}\bigg)\\\nonumber&-\frac{\sigma
r\mu_o(\bar{P_\theta}+\bar{P_z})}{6}\bigg(1-\frac{2m_o}{r}+\frac{8m_o}{l}\bigg)-\frac{\sigma
r(\lambda+\sigma)\mu_o(\bar{P_\theta}-\bar{P_z})}{6}\bigg(1-\frac{2m_o}{r}\\\nonumber&
+\frac{8m_o}{l}\bigg)+\frac{r\sigma^2}{36}(\bar{P_\theta}+\bar{P_z})(P_{ro}+P_{\theta
o}+P_{zo})\bigg(1-\frac{2m_o}{r}+\frac{8m_o}{l}\bigg)-\frac{r\sigma^2\mu_o}{12}(\bar{P_\theta}
\\\nonumber&+\bar{P_z})\bigg(1-\frac{2m_o}{r}+\frac{8m_o}{l}\bigg)+\frac{r\sigma\mu_o\bar{\mu}}{2}\bigg(1-\frac{2m_o}{r}+\frac{8m_o}{l}\bigg)
+\frac{r\sigma(\lambda+\sigma)\mu_o\bar{\mu}}{2}\bigg(1\\\nonumber&-\frac{2m_o}{r}+\frac{8m_o}{l}\bigg)
-\frac{r\sigma^2\bar{\mu}}{12}(P_{ro}+P_{\theta
o}+P_{zo})\bigg(1-\frac{2m_o}{r}+\frac{8m_o}{l}\bigg)+\frac{r\sigma^2\bar{\mu}\mu_o}{4}\\\nonumber
&\times\bigg(1-\frac{2m_o}{r}+\frac{8m_o}{l}\bigg)-\frac{r\mu_o(w_o+w_1r)}{\mu_o(1+\lambda+\sigma)}\bigg(1-\frac{m_o}{r}
+\frac{8m_o}{l}\bigg)\bigg[P'_{ro}+(\lambda+\sigma)P'_{ro}
\\\nonumber&-\frac{\sigma}{2}\mu'_o+(1+\lambda+\sigma)\frac{P_{ro}-P_{\theta
o}}{r}+\frac{\sigma}{6}(P'_{ro}+P'_{\theta
o}+P'_{zo})\bigg]-\frac{r(\lambda+\sigma)\mu_o(w_o+w_1r)}{\mu_o(1+\lambda+\sigma)}\\\nonumber&\times\bigg(1-\frac{m_o}{r}
+\frac{8m_o}{l}\bigg)\bigg[P'_{ro}+(\lambda+\sigma)P'_{ro}-\frac{\sigma}{2}\mu'_o+(1
+\lambda+\sigma)\frac{P_{ro}-P_{\theta
o}}{r}+\frac{\sigma}{6}\\\nonumber&\times(P'_{ro}+P'_{\theta
o}+P'_{zo})\bigg]-\frac{r\sigma\mu_o(w_o+w_1r)}{2\mu_o(1+\lambda+\sigma)}\bigg(1-\frac{m_o}{r}
+\frac{8m_o}{l}\bigg)\bigg[P'_{ro}+(\lambda+\sigma)P'_{ro}\\\nonumber&-\frac{\sigma}{2}\mu'_o+(1
+\lambda+\sigma)\frac{P_{ro}-P_{\theta
o}}{r}+\frac{\sigma}{6}(P'_{ro}+P'_{\theta
o}+P'_{zo})\bigg]+\bigg(1-\frac{m_o}{r}
+\frac{8m_o}{l}\bigg)\\\nonumber&\times\frac{r\sigma(P_{ro}+P_{\theta
o}+P_{zo})(w_o+w_1r)}{6\mu_o(1+\lambda+\sigma)}\bigg[P'_{ro}+(\lambda+\sigma)P'_{ro}+(1+\lambda+\sigma)\frac{P_{ro}-P_{\theta
o}}{r}\\\nonumber
&-\frac{\sigma}{2}\mu'_o+\frac{\sigma}{6}(P'_{ro}+P'_{\theta
o}+P'_{zo})\bigg]+P_{\theta
o}(w_o+w_1r)\bigg(1+\frac{m_o}{r}\bigg)+P_{\theta
o}(w_o+w_1r)\\\nonumber&\times(\lambda+\sigma)\bigg(1+\frac{m_o}{r}\bigg)
+\frac{\sigma}{6}(w_o+w_1r)(P_{ro}+P_{\theta
o}+P_{zo})\bigg(1+\frac{m_o}{r}\bigg)-\frac{\sigma\mu_o}{2}(w_o\\\nonumber&+w_1r)\bigg(1
+\frac{m_o}{r}\bigg)+\frac{r\sigma(\bar{P_r}+\bar{P_\theta}+\bar{P_z})}
{6e^{\sqrt{\zeta_{\Sigma(e)}}t}}
-\frac{r\sigma(\bar{P_\theta'}+\bar{P_z'})}
{6(1+\lambda+\sigma)e^{\sqrt{\zeta_{\Sigma(e)}}
t}}-\frac{r\sigma\bar{\mu}}{2e^{\sqrt{\zeta_{\Sigma(e)}}
t}}\\\label{64}&+\frac{r(\lambda+\sigma)\bar{P_\theta}}{e^{\sqrt{\zeta_{\Sigma(e)}}
t}}+\frac{r\sigma\bar{\mu'}}{2(1+\lambda+\sigma)e^{\sqrt{\zeta_{\Sigma(e)}}
t}}=0.
\end{align}

\noindent Further, to obtain instability conditions in Newtonian
limit, we assume $\mu_o \gg P_{ro}$ and $\mu_o \gg P_{\theta o}$,
while neglecting all ppN order terms. This results in
\begin{align}\nonumber
&-\bigg(6k+\frac{r^3(w_o+w_1r)}{1+\lambda+\sigma}\bigg)rP'_{ro}-k(9P_{ro}-7P_{\theta
o})-r^3(w_o+w_1r)(P_{ro}-2P_{\theta o})\\\nonumber
&-k\zeta_{\Sigma(e)}+2k\zeta_{\Sigma(e)}\mu_or^2+k\zeta_{\Sigma(e)}\frac{m_o}{r}
-\frac{6kr\sigma}{6(1+\lambda+\sigma)}(P'_{ro}+P'_{\theta
o}+P'_{zo})-6k\\\nonumber&\times\frac{r(\lambda+\sigma)}{1+\lambda+\sigma}P'_{ro}+\frac{6kr\sigma\mu'_o}{2(1+\lambda+\sigma)}
-\frac{r^3\sigma\mu_o}{6}(\bar{P_\theta}+\bar{P_z})+\frac{r^3\sigma\mu_o\bar{\mu}}{2}
+k\zeta_{\Sigma(e)}(\lambda\\\nonumber&+\sigma)\mu_or^2-k\zeta_{\Sigma(e)}\frac{\sigma
r^2}{6}(P_{ro}+P_{\theta
o}+P_{zo})-k\zeta_{\Sigma(e)}\frac{\sigma\mu_or^2}{2}-\frac{3rk(\lambda+\sigma)\mu_o}{\mu_o(1+\lambda+\sigma)}
\bigg[P'_{ro}\\\nonumber&+(\lambda+\sigma)P'_{ro}+\frac{\sigma}{6}(P'_{ro}+P'_{\theta
o}+P'_{zo})-\frac{\sigma}{2}\mu'_o+(1+\lambda+\sigma)\frac{P_{ro}-P_{\theta
o}}{r}\bigg]-3k\\\nonumber&\times\frac{\sigma\mu_or}{2\mu_o(1+\lambda+\sigma)}\bigg[P'_{ro}+(\lambda+\sigma)P'_{ro}+\frac{\sigma}{6}(P'_{ro}+P'_{\theta
o}+P'_{zo})-\frac{\sigma}{2}\mu'_o+(1+\lambda\\\nonumber&+\sigma)\frac{P_{ro}-P_{\theta
o}}{r}\bigg]-2kr^2P_{ro}(\lambda+\sigma)\mu_o+2kr^2P_{ro}\frac{\sigma}{6}(P_{ro}+P_{\theta
o}+P_{zo})-kP_{ro}\\\nonumber&\times
r^2\sigma\mu_o-\frac{\sigma}{6}r^4\mu_o(\bar{P_\theta}+\bar{P_z})-\frac{\sigma}{6}r^4(\lambda+\sigma)\mu_o(\bar{P_\theta}+\bar{P_z})
+\frac{\sigma^2r^4}{36}(\bar{P_\theta}+\bar{P_z})\\\nonumber&\times(P_{ro}+P_{\theta
o}+P_{zo})-\frac{\sigma^2r^4\mu_o}{12}(\bar{P_\theta}+\bar{P_z})+\frac{\sigma\bar{\mu}
r^4\mu_o}{2}+\frac{\sigma\bar{\mu}
r^4(\lambda+\sigma)\mu_o}{2}-r^4\\\nonumber&\times\frac{\bar{\mu}\sigma^2}{12}(P_{ro}+P_{\theta
o}+P_{zo})+\frac{r^4\mu_o\bar{\mu}\sigma^2}{4}-\frac{r^4(w_o+w_1r)}{1+\lambda+\sigma}(\lambda+\sigma)P'_{ro}-\frac{r^4\sigma}{6}\\\nonumber&\times
\frac{(w_o+w_1r)}{1+\lambda+\sigma}(P'_{ro}+P'_{\theta
o}+P'_{zo})+\frac{\sigma
r^4(w_o+w_1r)}{2(1+\lambda+\sigma)}\mu'_o-\frac{r^4(w_o+w_1r)}{\mu_o(1+\lambda+\sigma)}\\\nonumber&\times\mu_o(\lambda
+\sigma)\bigg[P'_{ro}+(\lambda+\sigma)P'_{ro}+\frac{\sigma}{6}(P'_{ro}+P'_{\theta
o}+P'_{zo})-\frac{\sigma}{2}\mu'_o+(1+\lambda\\\nonumber&+\sigma)\frac{P_{ro}-P_{\theta
o}}{r}\bigg]-\frac{r^4(w_o+w_1r)\sigma\mu_o}{2\mu_o(1+\lambda+\sigma)}\bigg[P'_{ro}+(\lambda+\sigma)P'_{ro}+\frac{\sigma}{6}(P'_{ro}+P'_{\theta
o}\\\nonumber&+P'_{zo})-\frac{\sigma}{2}\mu'_o+(1+\lambda+\sigma)\frac{P_{ro}-P_{\theta
o}}{r}\bigg]+\frac{r^4(w_o+w_1r)\sigma}{6\mu_o(1+\lambda+\sigma)}(P_{ro}+P_{\theta
o}\\\nonumber&+P_{zo})\bigg[P'_{ro}+(\lambda+\sigma)P'_{ro}+\frac{\sigma}{6}(P'_{ro}+P'_{\theta
o}+P'_{zo})-\frac{\sigma}{2}\mu'_o+(1+\lambda+\sigma)\\\nonumber&\times\frac{P_{ro}-P_{\theta
o}}{r}\bigg]+r^3(w_o+w_1r)P_{\theta
o}(\lambda+\sigma)+\frac{\sigma}{6}r^3(w_o+w_1r)(P_{ro}+P_{\theta
o}\\\nonumber&+P_{zo})-\frac{\sigma}{2}r^3\mu_o(w_o+w_1r)+\frac{r^3\sigma(\bar{P_r}+\bar{P_\theta}+\bar{P_z})}
{6e^{\sqrt{\zeta_{\Sigma(e)}}t}}
-\frac{r^3\sigma(\bar{P_\theta'}+\bar{P_z'})}
{6(1+\lambda+\sigma)e^{\sqrt{\zeta_{\Sigma(e)}}
t}}\\\label{65}&-\frac{r^3\sigma\bar{\mu}}{2e^{\sqrt{\zeta_{\Sigma(e)}}
t}}+\frac{r^3(\lambda+\sigma)\bar{P_\theta}}{e^{\sqrt{\zeta_{\Sigma(e)}}
t}}+\frac{r^3\sigma\bar{\mu'}}{2(1+\lambda+\sigma)e^{\sqrt{\zeta_{\Sigma(e)}}
t}}=0.
\end{align}
\noindent It is well-known that radial pressure diminishes during
expansion-free collapse, consistent with the condition $P_{ro} < 0$
and as further supported by Eq.\eqref{14}. Consequently, the
preceding equation simplifies to
\begin{align}\nonumber &
k\zeta_{\Sigma(e)}+k(9P_{ro}-7P_{\theta
o})+r^3(w_o+w_1r)(P_{ro}-2P_{\theta o})
+2k\zeta_{\Sigma(e)}\bigg[\mu_or^2+\frac{l}{8r}\int^r_{r_{\Sigma(i)}}\\\nonumber
&\times\bigg(r\mu_o+(\lambda+\sigma)r\mu_o-\frac{\sigma
r}{6}(P_{ro}+P_{\theta
o}+P_{zo})+\frac{\sigma}{2}r\mu_o\bigg)dr\bigg]+\frac{kr\sigma}{1+\lambda+\sigma}
(P'_{ro}\\\nonumber&+P'_{\theta
o}+P'_{zo})+6k\frac{r(\lambda+\sigma)}{1+\lambda+\sigma}P'_{ro}-\frac{3kr\sigma\mu'_o}{1
+\lambda+\sigma}+\frac{r^3\sigma\mu_o}{6}(\bar{P_\theta}+\bar{P_z})
-\frac{r^3\sigma\mu_o\bar{\mu}}{2}\\\nonumber&-k\zeta_{\Sigma(e)}(\lambda+\sigma)\mu_or^2+k\zeta_{\Sigma(e)}\frac{\sigma
r^2}{6}(P_{ro}+P_{\theta
o}+P_{zo})+k\zeta_{\Sigma(e)}\frac{\sigma\mu_or^2}{2}+\frac{3kr}{\mu_o}\\\nonumber&\times\frac{(\lambda
+\sigma)\mu_o}{1+\lambda+\sigma}
\bigg[P'_{ro}+(\lambda+\sigma)P'_{ro}+\frac{\sigma}{6}(P'_{ro}+P'_{\theta
o}+P'_{zo})-\frac{\sigma}{2}\mu'_o+(1+\lambda+\sigma)\\\nonumber&\times\frac{P_{ro}-P_{\theta
o}}{r}\bigg]+3k\frac{\sigma\mu_or}{2\mu_o(1+\lambda+\sigma)}\bigg[P'_{ro}+(\lambda+\sigma)P'_{ro}+\frac{\sigma}{6}(P'_{ro}+P'_{\theta
o}+P'_{zo})\\\nonumber&-\frac{\sigma}{2}\mu'_o+(1+\lambda+\sigma)\frac{P_{ro}-P_{\theta
o}}{r}\bigg]+2kr^2P_{ro}(\lambda+\sigma)\mu_o-2kr^2P_{ro}\frac{\sigma}{6}(P_{ro}+P_{\theta
o}\\\nonumber&+P_{zo})+kP_{ro}r^2\sigma\mu_o+\frac{\sigma}{6}r^4\mu_o(\bar{P_\theta}
+\bar{P_z})+\frac{\sigma}{6}r^4(\lambda+\sigma)\mu_o(\bar{P_\theta}+\bar{P_z})
-\frac{\sigma^2r^4}{36}(\bar{P_\theta}\\\nonumber&+\bar{P_z})(P_{ro}+P_{\theta
o}+P_{zo})+\frac{\sigma^2r^4\mu_o}{12}(\bar{P_\theta}+\bar{P_z})-\frac{\sigma\bar{\mu}
r^4\mu_o}{2}-\frac{\sigma\bar{\mu}
r^4(\lambda+\sigma)\mu_o}{2}+r^4\\\nonumber&\times\frac{\bar{\mu}\sigma^2}{12}(P_{ro}+P_{\theta
o}+P_{zo})-\frac{r^4\mu_o\bar{\mu}\sigma^2}{4}+\frac{r^4(w_o+w_1r)}{1+\lambda+\sigma}(\lambda
+\sigma)P'_{ro}+\frac{r^4\sigma}{6}(P'_{ro}\\\nonumber&+P'_{\theta
o}+P'_{zo}) \frac{(w_o+w_1r)}{1+\lambda+\sigma}-\frac{\sigma
r^4(w_o+w_1r)}{2(1+\lambda+\sigma)}\mu'_o+\frac{r^4(w_o+w_1r)}{\mu_o(1+\lambda
+\sigma)}\mu_o(\lambda
+\sigma)\bigg[P'_{ro}\\\nonumber&\times+(\lambda+\sigma)P'_{ro}+\frac{\sigma}{6}(P'_{ro}+P'_{\theta
o}+P'_{zo})-\frac{\sigma}{2}\mu'_o+(1+\lambda+\sigma)\frac{P_{ro}-P_{\theta
o}}{r}\bigg]+r^4\\\nonumber&\times\frac{(w_o+w_1r)\sigma\mu_o}{2\mu_o(1+\lambda+\sigma)}\bigg[P'_{ro}+(\lambda+\sigma)P'_{ro}+\frac{\sigma}{6}(P'_{ro}+P'_{\theta
o}+P'_{zo})-\frac{\sigma}{2}\mu'_o+(1+\lambda\\\nonumber&+\sigma)\frac{P_{ro}-P_{\theta
o}}{r}\bigg]-\frac{r^4(w_o+w_1r)\sigma}{6\mu_o(1+\lambda+\sigma)}(P_{ro}+P_{\theta
o}+P_{zo})\bigg[P'_{ro}+(\lambda+\sigma)P'_{ro}+\frac{\sigma}{6}\\\nonumber&\times(P'_{ro}+P'_{\theta
o}+P'_{zo})-\frac{\sigma}{2}\mu'_o+(1+\lambda+\sigma)\frac{P_{ro}-P_{\theta
o}}{r}\bigg]-r^3(w_o+w_1r)P_{\theta
o}(\lambda\\\nonumber&+\sigma)-\frac{\sigma}{6}r^3(w_o+w_1r)(P_{ro}+P_{\theta
o}+P_{zo})+\frac{\sigma}{2}r^3\mu_o(w_o+w_1r)+\frac{r^3\sigma\bar{\mu}}{2e^{\sqrt{\zeta_{\Sigma(e)}}
t}}\\\nonumber&-\frac{r^3\sigma(\bar{P_r}+\bar{P_\theta}+\bar{P_z})}
{6e^{\sqrt{\zeta_{\Sigma(e)}}t}}+\frac{r^3\sigma(\bar{P_\theta'}+\bar{P_z'})}
{6(1+\lambda+\sigma)e^{\sqrt{\zeta_{\Sigma(e)}}
t}}-\frac{r^3\sigma\bar{\mu'}}{2(1+\lambda+\sigma)e^{\sqrt{\zeta_{\Sigma(e)}}
t}}\\\label{66}
&-\frac{r^3(\lambda+\sigma)\bar{P_\theta}}{e^{\sqrt{\zeta_{\Sigma(e)}}
t}}=\bigg(6k+\frac{r^3(w_o+w_1r)}{1+\lambda+\sigma}\bigg)r|P'_{ro}|.
\end{align}
\\
\textbf{Data Availability Statement:} No new data is generated in
this study.

\end{document}